%% file: MT_time_difference-manuscript.tex
\documentclass[10pt,journal,letterpaper]{IEEEtran}
\usepackage[T1]{fontenc}
\usepackage{mathtools,amssymb,amsfonts,amsthm}
\usepackage{graphicx,overpic}
\usepackage{textcomp,nicefrac}
\usepackage{bm}
\usepackage{microtype}
\usepackage[hyphens]{url}
\usepackage[hidelinks]{hyperref}

\DeclareFontShape{T1}{ptm}{m}{scit}{<->ssub * ptm/m/it}{}

\newtheorem{definition}{Definition}

\newtheorem{proposition}{Proposition}
\newtheorem{theorem}{Theorem}
\newtheorem{corollary}{Corollary}
\newtheorem{example}{Example}
\newcounter{thmpart}[theorem]
\renewcommand{\thethmpart}{\roman{thmpart}}
\newcounter{corpart}[corollary]
\renewcommand{\thecorpart}{\roman{corpart}}
\newcounter{figurepanel}[figure]

\theoremstyle{remark}

\theoremstyle{plain}

\newcommand{\R}{\mathbb{R}}

\newcommand{\Prob}{\mathbb{P}}
\newcommand{\Exp}{\mathbb{E}}
\newcommand{\ind}{\mathbf{1}}

\begin{document}
\bstctlcite{IEEE:BSTcontrol}
\setlength{\abovedisplayskip}{5.25pt}
\setlength{\belowdisplayskip}{\abovedisplayskip}
\setlength{\abovedisplayshortskip}{\abovedisplayskip}
\setlength{\belowdisplayshortskip}{\abovedisplayskip}
\raggedbottom
\clubpenalty=10000
\widowpenalty=10000
\displaywidowpenalty=10000
\interdisplaylinepenalty=10000
\setlength{\emergencystretch}{5em}

\title{Multi-Threshold Sampling: Estimating Waveform Onset Differences from First Recorded Crossing Times}

\author{Ao Qiu and Qingguo Xie
  \thanks{This work was supported in part by the National Natural Science Foundation of China under Grant 625B2079, Grant 61927801, Grant 62250002, and Grant 62050288. \textit{(Corresponding author: Qingguo Xie.)}}%
  \thanks{Ao Qiu is with the Department of Biomedical Engineering, Huazhong University of Science and Technology, Wuhan 430074 China (e-mail: aqiu@hust.edu.cn).}%
  \thanks{Qingguo Xie is with the Department of Biomedical Engineering, Huazhong University of Science and Technology, Wuhan 430074 China; with the Wuhan National Laboratory for Optoelectronics, Wuhan 430074 China; and with the Department of Electronic Engineering and Information Science, University of Science and Technology of China, Hefei 230026 China (e-mail: qgxie@hust.edu.cn).}}

\maketitle

\begin{abstract}
Multi-threshold sampling records crossing times at prescribed thresholds, offering a potentially simpler, lower-power alternative to uniform time-domain sampling for high-speed pulse acquisition. A central design problem is to establish the precision limit for estimating the onset difference between two waveforms and to identify threshold settings and estimators that approach it. We previously constructed the multi-threshold sampling operator by composing crossing, timing, and selection operators and derived the joint cumulative distribution function of first recorded crossing times. In this paper, we estimate the onset difference by subtracting weighted channel means of these times and obtain the estimator's conditional bias and variance with the previously derived distribution functions. We prove that the difference of arithmetic means minimizes conditional variance among shift-equivariant linear estimators when each channel's nominal thresholds coincide. For the same complete records at a common level, averaging more times per channel yields progressively smaller gains in coincidence time resolution when the sampler contribution to the estimator's variance is positive. We then bound how much varying the thresholds and weights can reduce conditional channel variance below the equal-threshold benchmark, and our numerical experiment shows that the improvement in coincidence time resolution is small. A conditional Cram\'er--Rao bound is derived for locally unbiased estimation. Using these results, engineers can improve precision by adding thresholds at a common level and averaging the recorded times equally, using the bound for each setting as a benchmark.
\end{abstract}

\begin{IEEEkeywords}
Conditional variance, Cram\'er--Rao bound, first recorded crossing times, multi-threshold sampling, waveform onset difference.
\end{IEEEkeywords}

\section{Introduction}
\label{sec:introduction}

Multi-threshold sampling encodes a waveform by recording when it crosses prescribed amplitude levels~\cite{xie2005new,sayiner1996level}. Uniform time-domain sampling, by contrast, measures the waveform amplitude at regularly spaced times~\cite{shannon1949communication}. When a few crossings capture the information of interest in a fast pulse, comparators and time-to-digital converters can replace a high-speed waveform digitizer~\cite{xi2013fpga}, simplifying the readout electronics and reducing power consumption~\cite{palka2017multichannel}. Applications include detector readout in oil well logging~\cite{zhao2023fpga} and photon-counting X-ray imaging~\cite{zhang2024feasibility}, as well as coincidence timing in positron emission tomography~\cite{kim2009multi}.

For a given set of thresholds, there is a limit to how precisely the difference between two waveform onsets can be estimated from their first recorded crossing times. Designing a coincidence readout therefore requires comparing the precision attainable at different threshold settings~\cite{deng2017threshold,genat2009signal} and choosing an estimator that approaches the limit at the selected setting~\cite{deng2015quadratic}. Previous studies have examined how threshold placement affects coincidence timing when crossing times are fitted by linear regression~\cite{xie2009potentials}, and how closely optimized leading-edge timing approaches a lower bound based on photoelectron arrival times~\cite{derenzo2014fundamental}. In earlier work, we modeled the multi-threshold sampler as a sequence of three operations: detecting threshold crossings, assigning times to them, and selecting which ones to record. From this model we derived the joint cumulative distribution function (CDF) of the first recorded crossing times across thresholds~\cite{qiu2026sampling}.

In this paper, we use this CDF to calculate the bias and variance of the difference between weighted channel means, conditional on both channels recording. We prove that when the nominal thresholds coincide within each channel, no shift-equivariant linear estimator has lower conditional variance than the difference between the two arithmetic means. For the same pulse pairs recorded at every threshold in both channels, averaging the times from \(N\) thresholds at the common level divides the sampler contribution to channel variance by \(N\), while the waveform contribution remains unchanged. When the sampler contribution to the estimator's variance is positive, each additional threshold per channel yields a smaller reduction in coincidence time resolution (CTR). We also bound the further reduction in conditional channel variance possible by varying the threshold levels and weights. In our numerical experiment with four thresholds per channel, even the best such design on the tested grid offers little improvement in CTR over the best common level. Finally, we derive a Cram\'er--Rao bound (CRB) for locally unbiased estimation conditional on recording. For readout design, the variance formula quantifies the benefit of adding thresholds at a common level and averaging the recorded times equally, while the CRB provides a precision benchmark for each setting.

\section{Estimators of the Waveform Onset Difference}
\label{sec:estimator_construction}

The two detector channels use a common time coordinate. Channel \(i\) observes \(Y^{(i)}\) on its observation window \(\mathcal T_i\), a fixed compact interval. The signals are independent, and each belongs to the random-signal space of~\cite[Def.~1]{qiu2026sampling} on its window. For \(i\in\{1,2\}\), we follow~\cite[Supplemental Def.~9]{qiu2026sampling} and define the waveform onset of \(Y^{(i)}\) relative to the zero baseline by
\[
  t_{\mathrm{sig}}^{(i)}=t_{\mathrm{sig}}(Y^{(i)})
  \triangleq\inf\{t\in\mathcal T_i:\Prob\{Y^{(i)}(t)\ne 0\}>0\},
\]
with \(\inf\varnothing=+\infty\). Assume both onsets are finite and write \(\Delta t_{\mathrm{sig}}\triangleq t_{\mathrm{sig}}^{(1)}-t_{\mathrm{sig}}^{(2)}\).

Each channel uses the multi-threshold sampler of~\cite[Def.~5]{qiu2026sampling}. The two samplers operate independently. Their randomness is jointly independent of the signal pair \((Y^{(1)},Y^{(2)})\). Channel \(i\) has \(N_i\ge1\) thresholds, indexed by \(n\), and a fixed recording window \(W_i\), a bounded open interval. Different thresholds may be set to the same nominal amplitude level. Following~\cite[Def.~6]{qiu2026sampling}, let \(\tau_n^{(i)}\) be the first recorded crossing time at threshold \(n\) in \(W_i\), or \(+\infty\) if none is recorded. Write \(\bm\tau^{(i)}=(\tau_n^{(i)})_{n=1}^{N_i}\) and let \(\mathcal I_{\mathrm{rec}}^{(i)} =\{n\in\{1,\ldots,N_i\}:\tau_n^{(i)}<\infty\}\) be its recorded index set. The recording events for channel \(i\) and for both channels are, respectively,
\begin{equation}
  R_i\triangleq\{\mathcal I_{\mathrm{rec}}^{(i)}\ne\varnothing\},
  \qquad R\triangleq R_1\cap R_2.
  \label{eq:joint_recording_event}
\end{equation}
Assume \(\Prob(R)>0\). We evaluate the estimator conditionally on \(R\).

\begin{definition}[Estimator of the waveform onset difference]
\label{def:waveform_onset_difference_estimator}
An estimator of \(\Delta t_{\mathrm{sig}}\) on \(R\) has the form \(T_{1,2}(\bm\tau^{(1)},\bm\tau^{(2)})\). Each \(T_{i,j}\) is a real-valued Borel measurable rule on pairs of vectors of lengths \(N_i,N_j\), with entries in \(\R\cup\{+\infty\}\) and at least one finite entry per vector. Exchanging the channels also exchanges their settings, weights, and distributions of the first recorded crossing times. For every input pair \((\mathbf x,\mathbf y)\) of \(T_{1,2}\) and all \(c_1,c_2\in\R\), the rule satisfies shift equivariance and changes sign under channel exchange as follows.
\[
  \begin{aligned}
    T_{1,2}(\mathbf x+c_1,\mathbf y+c_2)
      &=T_{1,2}(\mathbf x,\mathbf y)+c_1-c_2,\\
    T_{2,1}(\mathbf y,\mathbf x)&=-T_{1,2}(\mathbf x,\mathbf y).
  \end{aligned}
\]
A scalar shift acts coordinatewise, with \(+\infty+c=+\infty\).
\end{definition}

\begin{example}[Difference of weighted channel means]
\label{ex:difference_of_channel_means}
For each channel \(i\), fix positive threshold weights \(w_n^{(i)}\). We define the weighted mean \(\bar\tau^{(i)}\) on \(R_i\) and the difference of the two means on \(R\) by
\begin{equation}
  \bar\tau^{(i)}\triangleq
    \frac{\sum_{n\in\mathcal I_{\mathrm{rec}}^{(i)}}w_n^{(i)}\tau_n^{(i)}}
         {\sum_{n\in\mathcal I_{\mathrm{rec}}^{(i)}}w_n^{(i)}},
  \quad
  \widehat{\Delta t}\triangleq\bar\tau^{(1)}-\bar\tau^{(2)}.
  \label{eq:mean_crossing_time_difference}
\end{equation}
Each mean is a convex combination of times in the bounded window \(W_i\) and hence lies in \(W_i\). Equal weights give the difference of the two arithmetic means.
\end{example}

\section{Conditional Bias and Variance}
\label{sec:multiple_thresholds}

We study the conditional bias and variance of the difference of weighted channel means in~\eqref{eq:mean_crossing_time_difference}. For a fixed joint law of the first recorded crossing times, Supplemental Proposition~\ref*{si-prop:supp_minimum_variance_estimator} gives the minimum conditional variance over the rules in Definition~\ref{def:waveform_onset_difference_estimator}. Supplemental Corollary~\ref*{si-cor:supp_weighted_mean_optimality} characterizes when the estimator in~\eqref{eq:mean_crossing_time_difference} attains this minimum.

\subsection{Bias}
\label{subsec:unbiasedness}

Given \(R\), the channel means remain independent, each with its law given \(R_i\). Their difference has conditional bias
\begin{equation}
  \begin{aligned}
    \Exp[\widehat{\Delta t}\mid R]-\Delta t_{\mathrm{sig}}
      &=\Exp[\bar\tau^{(1)}-t_{\mathrm{sig}}^{(1)}\mid R_1]\\
      &\quad{}-\Exp[\bar\tau^{(2)}-t_{\mathrm{sig}}^{(2)}\mid R_2].
  \end{aligned}
  \label{eq:conditional_bias}
\end{equation}
Thus, the estimator is conditionally unbiased if and only if the two mean recording delays are equal.

To evaluate the delays in~\eqref{eq:conditional_bias} under shared jitter, fix channel \(i\) and omit its superscript. List \(W_i\cap\Delta_i\mathbb Z\) as \(g_1<\cdots<g_m\), where \(\Delta_i>0\) is the quantization step. By default, timing jitter is independent across analog crossings. Under shared jitter, each threshold uses one draw for all its crossings, independently across thresholds~\cite[Sec.~IV-B1]{qiu2026sampling}.

The subscript \(\mathrm{sh}\) denotes shared jitter. In Propositions~\ref{prop:pairwise_variance_bound} and~\ref{prop:conditional_fisher_information}, probabilities and moments refer to the jitter model under consideration. Expectations of functions of \(Y\) alone use the signal law common to both models. The conditional CDF \(F_{n,\mathrm{sh}}(t\mid Y)=\Prob_{\mathrm{sh}}(\tau_n\le t\mid Y)\) includes the possibility of no record. Assume the path and boundary conditions of~\cite[Cor.~1, (32)]{qiu2026sampling} at each threshold and grid point. Taking the expectation in its range formula conditionally on \(Y\) gives \(F_{n,\mathrm{sh}}(g_j\mid Y)\). Given \(Y\), the recording probability at threshold \(n\) is \(p_{n,\mathrm{sh}}(Y)=F_{n,\mathrm{sh}}(g_m\mid Y)\). Conditional independence across thresholds gives
\[
 \Prob_{\mathrm{sh}}(R_i)
 =1-\Exp\!\left[\prod_{n=1}^{N_i}(1-p_{n,\mathrm{sh}}(Y))\right].
\]

In each channel, put \(d=g_m-g_1\) and group the indices by nominal threshold. With \(B_n(t)\) the single-threshold bound in~\cite[Eq.~(34)]{qiu2026sampling}, set
\[
 B(t)=\min\!\left\{1,\sum_G\Bigl[1-\prod_{n\in G}(1-B_n(t))\Bigr]\right\}.
\]

\begin{theorem}[Grid formula and error bound for the conditional bias]
\label{thm:grid_bias}
Assume \(\Prob_{\mathrm{sh}}(R_i)>0\) in both channels.

\refstepcounter{thmpart}\label{part:bias_grid}%
\textup{(\thethmpart) Shared-jitter formula.} The mean recording delay in channel \(i\) is \(\bar\mu_{\mathrm{sh}}-t_{\mathrm{sig}}^{(i)}\), with \(\bar\mu_{\mathrm{sh}}=\Exp_{\mathrm{sh}}[\bar\tau\mid R_i]\) given by
\begin{multline}
 \bar\mu_{\mathrm{sh}}=g_m-\frac{\Delta_i}{\Prob_{\mathrm{sh}}(R_i)}
   \Exp\!\Biggl[\sum_{n=1}^{N_i}\sum_{j<m}F_{n,\mathrm{sh}}(g_j\mid Y)\\
 {}\times\int_0^1\prod_{k\ne n}
   \bigl[1-p_{k,\mathrm{sh}}(Y)(1-x^{w_k/w_n})\bigr]\,dx\Biggr].
 \label{eq:shared_channel_mean}
\end{multline}

\refstepcounter{thmpart}\label{part:bias_error}%
\textup{(\thethmpart) Error bound for the shared-jitter approximation.} The error in each channel's mean recording delay satisfies
\begin{equation}
 \begin{aligned}
 &\bigl|\Exp[\bar\tau\mid R_i]-\bar\mu_{\mathrm{sh}}\bigr|\\
 &\quad\le\min\!\left\{d,\,
     \frac{\Delta_i\sum_{j<m} B(g_j)+d\,B(g_m)}{\Prob_{\mathrm{sh}}(R_i)}
     \right\}.
 \end{aligned}
 \label{eq:grid_bias_error}
\end{equation}
Summing over both channels bounds the absolute error in the conditional bias~\eqref{eq:conditional_bias}.
\end{theorem}

\begin{proof}
For (\ref{part:bias_grid}), suppose threshold \(n\) records. Let \(s\) be the total weight of the other recorded thresholds divided by \(w_n\). Then \(n\) has normalized weight \({1/(1+s)}=\int_0^1 x^s\,dx\). Given \(Y\), the other thresholds record independently of each other and of \(\tau_n\), so averaging \(x^s\) gives the product in~\eqref{eq:shared_channel_mean}. Each finite \(\tau_n\) satisfies \(g_m-\tau_n=\Delta_i\sum_{j<m}\ind\{\tau_n\le g_j\}\). A missed threshold contributes zero. Summing the weighted expectations and dividing by \(\Prob_{\mathrm{sh}}(R_i)\) gives \(g_m-\bar\mu_{\mathrm{sh}}\).

For (\ref{part:bias_error}), given \(Y\), couple the two conditional quantiles using one uniform draw per threshold, independently across thresholds, with \(+\infty\) last~\cite[Ch.~1, Sec.~3]{thorisson2000coupling}. At cutoff \(t\), the indicators \(\ind\{\tau_n\le t\}\) disagree with conditional probability \(u_n(t\mid Y)=\lvert\Prob(\tau_n\le t\mid Y)-F_{n,\mathrm{sh}}(t\mid Y)\rvert\). Since jitter is independent of the signal and crossings, each CDF given \(Y\) and the analog crossings depends only on the crossings. Conditional Jensen's inequality given \(Y\) and the bound in the proof of~\cite[Th.~1(ii)]{qiu2026sampling} give \(\Exp[u_n(t\mid Y)]\le B_n(t)\). Within each group \(G\), equal nominal thresholds and sampler laws give common values of \(u_n(t\mid Y)\) and \(B_n(t)\). For \(n\in G\), the probability of any disagreement in \(G\) is \(\Exp[1-(1-u_n(t\mid Y))^{|G|}]\) by conditional independence, hence at most \(1-(1-B_n(t))^{|G|}\) by concavity. A union bound gives \(B(t)\).

Set each model's channel mean to \(x=\Exp[\bar\tau\mid R_i]\) when its recorded index set is empty. The extended means have expectations \(x\) and \(x+\Prob_{\mathrm{sh}}(R_i)(\bar\mu_{\mathrm{sh}}-x)\) under independent and shared jitter, respectively. Different sets contribute at most \(d\,B(g_m)\) to the expected absolute difference. On a common nonempty set the normalized weights agree, so at each cutoff the weighted sums of indicators differ by at most one and only if some indicator differs. Summing over cutoffs bounds the contribution from matching sets by \(\Delta_i\sum_{j<m}B(g_j)\). Dividing by \(\Prob_{\mathrm{sh}}(R_i)\) gives the fraction in~\eqref{eq:grid_bias_error}. Both means lie in \([g_1,g_m]\), and the onsets cancel in the bias difference in~\eqref{eq:conditional_bias}.
\end{proof}

\subsection{Variance}
\label{subsec:variance}

The conditional variance of the estimator in~\eqref{eq:mean_crossing_time_difference} is
\begin{equation}
  \operatorname{Var}(\widehat{\Delta t}\mid R)
    =\sum_{i=1}^2\operatorname{Var}
       \bigl(\bar\tau^{(i)}\mid R_i\bigr).
  \label{eq:conditional_variance}
\end{equation}

Where \(\Prob(\tau_n<\infty\mid Y)>0\), let \(\mu_n(Y)\) and \(S_n^2(Y)\) denote the mean and variance of \(\tau_n\) conditional on both \(Y\) and \(\tau_n<\infty\). Where this probability is zero, set both to zero. For a nonempty recorded index set \(I\), write \(\widetilde w_n(I)=w_n/\sum_{k\in I}w_k\) for the normalized weight of \(n\in I\), and abbreviate \(\widetilde w_n(\mathcal I_{\mathrm{rec}})\) to \(\widetilde w_n\).

\begin{proposition}[Variance decomposition for the weighted channel mean]
\label{prop:conditional_variance}
For the weighted mean in~\eqref{eq:mean_crossing_time_difference}, with both sums over \(n\in\mathcal I_{\mathrm{rec}}\),
\begin{equation}
  \begin{aligned}
    \operatorname{Var}(\bar\tau\mid R_i)
      &=\operatorname{Var}\!\Bigl(\sum_n \widetilde w_n \mu_n(Y)\Bigm| R_i\Bigr)\\
      &\quad{}+\Exp\!\Bigl[\sum_n \widetilde w_n^2 S_n^2(Y)\Bigm| R_i\Bigr].
  \end{aligned}
  \label{eq:channel_conditional_variance}
\end{equation}
\end{proposition}

\begin{proof}
Given \(Y\), the first recorded crossing times are independent across thresholds because the threshold noise processes and jitter draws are independent across thresholds and selection acts separately at each one. Conditioning also on \(\mathcal I_{\mathrm{rec}}\) specifies for each threshold whether its time is finite. The recorded times therefore remain conditionally independent, with means \(\mu_n(Y)\) and variances \(S_n^2(Y)\). Their normalized weights are fixed given \(\mathcal I_{\mathrm{rec}}\). Applying the law of total variance under \(\Prob(\cdot\mid R_i)\) to \(\bar\tau\), conditioning on \((Y,\mathcal I_{\mathrm{rec}})\), gives \eqref{eq:channel_conditional_variance}.
\end{proof}

Extending the definition in~\cite[Supplemental Def.~11, (49)]{qiu2026sampling} to the recording event \(R\), we report CTR as the conditional standard deviation (SD) of our estimator on the Gaussian full width at half maximum scale used in~\cite[Sec.~II-B]{loignonhoule2023timing}:
\begin{equation}
 \mathrm{CTR}\triangleq 2\sqrt{2\ln 2}\,
 \sqrt{\operatorname{Var}(\widehat{\Delta t}\mid R)}.
 \label{eq:ctr_definition}
\end{equation}

For shared jitter in channel \(i\), suppose \(p_{n,\mathrm{sh}}(Y)>0\). Given both \(Y\) and \(\tau_n<\infty\), the CDF at \(g_j\) is \(c_{n,j}(Y)=F_{n,\mathrm{sh}}(g_j\mid Y)/p_{n,\mathrm{sh}}(Y)\). The grid formulas of~\cite[Cor.~2(i), (36)]{qiu2026sampling} then give
\[
\begin{aligned}
 \mu_{n,\mathrm{sh}}(Y)&=g_m-\Delta_i\sum_{j=1}^{m-1}c_{n,j}(Y),\\
 S_{n,\mathrm{sh}}^2(Y)&=\Delta_i^2\sum_{j=1}^{m-1}\bigl(1-c_{n,j}(Y)\bigr)\\
 &\qquad{}\times\left(c_{n,j}(Y)+2\sum_{k=1}^{j-1}c_{n,k}(Y)\right).
\end{aligned}
\]
When \(p_{n,\mathrm{sh}}(Y)=0\), set both moments to zero by convention.

For \(I\subseteq\{1,\ldots,N_i\}\), conditional independence gives
\[
 \Prob_{\mathrm{sh}}(\mathcal I_{\mathrm{rec}}=I\mid Y)
 =\prod_{n\in I}p_{n,\mathrm{sh}}(Y)\prod_{n\notin I}(1-p_{n,\mathrm{sh}}(Y)).
\]
Given \(Y\) and a nonempty recorded index set \(I\), the shared-jitter mean of \(\bar\tau\) is \(\mu_{I,\mathrm{sh}}(Y)=\sum_{n\in I}\widetilde w_n(I)\,\mu_{n,\mathrm{sh}}(Y)\). Given \(R_i\) alone, its mean is \(\bar\mu_{\mathrm{sh}}\) in~\eqref{eq:shared_channel_mean}.

Let \(C=(C_n)_{n=1}^{N_i}\), where \(C_n\) is the point measure of analog crossing times with direction mark \(\pm1\) at threshold \(n\)~\cite[Sec.~IV-B1]{qiu2026sampling}. Given \(C\), the threshold records are independent under either jitter model. The probabilities of the recorded index sets thus factor as above with \(C\) in place of \(Y\), but can differ between models. The law of \((C,\mathcal I_{\mathrm{rec}})\) given \(R_i\) has density \(\Prob(\mathcal I_{\mathrm{rec}}=I\mid C)/\Prob(R_i)\) relative to the law of \(C\) and counting measure on nonempty sets \(I\). Under shared jitter both probabilities carry the subscript \(\mathrm{sh}\). Let \(\nu_*\) have the smaller of these two densities at each \((C,I)\). Subtracting \(\nu_*\) from either law leaves mass \(\rho=1-\int d\nu_*\)~\cite[Ch.~3, Th.~8.1]{thorisson2000coupling}.

Given \(C\) and \(\mathcal I_{\mathrm{rec}}=I\) in the common part, let \(\delta_{n,j}\) be the CDF of \(\tau_n\) at \(g_j\) under independent jitter minus its CDF under shared jitter, for \(n\in I\) and \(j<m\). Choose measurable bounds \(|\delta_{n,j}|\le b_{n,j}\le1\). Use \(\mu_{n,\mathrm{sh}}(C)\) and \(\mu_{I,\mathrm{sh}}(C)\) for the corresponding shared-jitter means conditional on \(C\) in place of \(Y\). Even at equal nominal thresholds, the crossing configurations \(C_n\) can differ, so the means \(\mu_{n,\mathrm{sh}}(C)\) can differ across recorded thresholds. Set
\[
 \begin{aligned}
 e_n&=\Delta_i\sum_{j<m}b_{n,j},\\
 L_{n,j}&=\widetilde w_n\Delta_i\bigl\{
   \widetilde w_n(g_j+g_{j+1}-2\mu_{n,\mathrm{sh}}(C))\\
   &\qquad{}+2(\mu_{I,\mathrm{sh}}(C)-\bar\mu_{\mathrm{sh}})\bigr\}.
 \end{aligned}
\]
In the following integrals \(n,k\in I\), \(j<m\), and \(n\ne k\) denotes ordered pairs. Use the error bounds
\[
 \begin{aligned}
 \varepsilon_\mu&=\rho d+\int\sum_n\widetilde w_ne_n\,d\nu_*,\\
 \varepsilon_-=\varepsilon_+
   &=\rho\max\{(\bar\mu_{\mathrm{sh}}-g_1)^2,
               (g_m-\bar\mu_{\mathrm{sh}})^2\}\\
   &\;{}+\int\!\biggl(\sum_{n,j}|L_{n,j}|b_{n,j}
               +\sum_{n\ne k}\widetilde w_n\widetilde w_k e_ne_k\biggr)\,d\nu_*.
 \end{aligned}
\]
If all \(\delta_{n,j}\ge0\) almost everywhere under \(\nu_*\), replace \(|L_{n,j}|\) by \(\max(L_{n,j},0)\) in \(\varepsilon_-\) and by \(\max(-L_{n,j},0)\) in \(\varepsilon_+\), and omit the sum over \(n\ne k\) from \(\varepsilon_-\). The bound using only \(B(t)\) is
\[
 \varepsilon_0=
 \frac{2d\Delta_i\sum_{j<m}B(g_j)+d^2B(g_m)}{\Prob_{\mathrm{sh}}(R_i)}.
\]

\begin{theorem}[Grid formula and error bounds for the conditional variance]
\label{thm:arbitrary_grid_variance}
Consider arbitrary nominal thresholds and fixed positive weights in~\eqref{eq:mean_crossing_time_difference}, with \(\Prob_{\mathrm{sh}}(R_i)>0\).

\refstepcounter{thmpart}\label{part:arbitrary_grid}%
\textup{(\thethmpart) Shared-jitter formula.} The conditional variance is
\begin{multline}
 \operatorname{Var}_{\mathrm{sh}}(\bar\tau\mid R_i)
 =\frac{1}{\Prob_{\mathrm{sh}}(R_i)}\,\Exp\!\sum_{I\ne\varnothing}
       \Prob_{\mathrm{sh}}(\mathcal I_{\mathrm{rec}}=I\mid Y)\\
 {}\times\left[(\mu_{I,\mathrm{sh}}(Y)-\bar\mu_{\mathrm{sh}})^2+
       \sum_{n\in I}\widetilde w_n(I)^2\,S_{n,\mathrm{sh}}^2(Y)\right].
 \label{eq:arbitrary_grid_variance}
\end{multline}

\refstepcounter{thmpart}\label{part:arbitrary_error}%
\textup{(\thethmpart) Error bounds for the shared-jitter approximation.} Both variances lie in \([0,d^2/4]\), and
\begin{equation}
\begin{aligned}
 &\operatorname{Var}(\bar\tau\mid R_i)-\operatorname{Var}_{\mathrm{sh}}(\bar\tau\mid R_i)\\
 &\quad\in\bigl[-\min\{\varepsilon_0,\varepsilon_-+\varepsilon_\mu^2\},
                  \min\{\varepsilon_0,\varepsilon_+\}\bigr].
\end{aligned}
\label{eq:arbitrary_grid_error}
\end{equation}
\end{theorem}

\begin{proof}
For (\ref{part:arbitrary_grid}), given \(Y\) and the nonempty recorded index set \(I\), the recorded times are independent by Proposition~\ref{prop:conditional_variance}, so their variances add with coefficients \(\widetilde w_n(I)^2\). The law of total variance given \(R_i\) yields~\eqref{eq:arbitrary_grid_variance}.

For (\ref{part:arbitrary_error}), fix \(C\) and a nonempty recorded index set \(I\) in the common part. By conditional independence given \(C\), conditioning further on \(\mathcal I_{\mathrm{rec}}=I\) divides the CDF of each \(\tau_n\), \(n\in I\), by its value at \(g_m\). Under shared jitter the numerator is the probability that a common shift puts at least one crossing in \(W_i\cap(-\infty,g_j]\) after quantization. Under independent jitter the probability of no such crossing is the product of the individual miss probabilities. These give \(\delta_{n,j}\) after normalization. To bound \(|\delta_{n,j}|\), sum the bounds on the absolute unnormalized CDF differences at \(g_j\) and \(g_m\) and divide by \(\Prob_{\mathrm{sh}}(\tau_n<\infty\mid C)\).

For any grid function \(f\), summation by parts gives the difference of its conditional expectations (independent minus shared) as \(-\sum_{j<m}[f(g_{j+1})-f(g_j)]\delta_{n,j}\) when evaluated at \(\tau_n\). Thus the conditional mean difference at \(n\) is \(\delta_n=-\Delta_i\sum_{j<m}\delta_{n,j}\), with \(|\delta_n|\le e_n\). Write
\[
 \bar\tau-\bar\mu_{\mathrm{sh}}=(\mu_{I,\mathrm{sh}}(C)-\bar\mu_{\mathrm{sh}})+\sum_{n\in I}\widetilde w_n(\tau_n-\mu_{n,\mathrm{sh}}(C)).
\]
Square this identity and apply the grid formula to \(f(t)=(t-\mu_{n,\mathrm{sh}}(C))^2\). For distinct thresholds the conditional expectation of the product of their centered times is \(\delta_n\delta_k\) under independent jitter and zero under shared jitter. The difference of the conditional second moments about \(\bar\mu_{\mathrm{sh}}\) is therefore
\[
 -\sum_{n,j}L_{n,j}\delta_{n,j}
 +\sum_{n\ne k}\widetilde w_n\widetilde w_k\delta_n\delta_k .
\]
When every \(\delta_{n,j}\ge0\), each \(\delta_n\le0\), so the second sum is nonnegative. The first sum can then be bounded separately above and below using the negative and positive parts of \(L_{n,j}\), respectively.

Integrate over \(\nu_*\). The remaining measures each have mass \(\rho\), so their integrals of any bounded function differ by at most \(\rho\) times its range width. Applying this to \(\bar\tau\) and \((\bar\tau-\bar\mu_{\mathrm{sh}})^2\) gives a mean difference of magnitude at most \(\varepsilon_\mu\) and a second-moment difference in \([-\varepsilon_-,\varepsilon_+]\). Under independent jitter the variance equals the second moment about \(\bar\mu_{\mathrm{sh}}\) minus \((\Exp[\bar\tau\mid R_i]-\bar\mu_{\mathrm{sh}})^2\), yielding the lower-end correction.

For \(\varepsilon_0\), use the coupling of Theorem~\ref{thm:grid_bias}\textup{(\ref{part:bias_error})}. For \(x\in[g_1,g_m]\), let \(\ell(x)=\Exp[(\bar\tau-x)^2\mid R_i]\) under independent jitter and let \(\ell_{\mathrm{sh}}(x)\) be its shared-jitter counterpart. In both models, subtract \(\ell(x)\) from the squared loss on \(R_i\) and set the result to zero off \(R_i\). The resulting loss has expectation zero under independent jitter and \(\Prob_{\mathrm{sh}}(R_i)(\ell_{\mathrm{sh}}(x)-\ell(x))\) under shared jitter.

On matching nonempty recorded index sets the normalized weights agree. Summing the differences of the weighted crossing indicators over \(j<m\) bounds the contribution from these sets to the expected absolute difference of the means by \(\Delta_i\sum_{j<m}B(g_j)\). The squared loss is \(2d\)-Lipschitz on \([g_1,g_m]\). On a common empty set both losses vanish. Different sets occur with probability at most \(B(g_m)\), and their centered losses differ by at most \(d^2\). Thus \(|\ell_{\mathrm{sh}}(x)-\ell(x)|\le\varepsilon_0\).

Minimizing each expected squared loss over \(x\in[g_1,g_m]\) gives the corresponding conditional variance, so the same bound holds for the variance difference. Both variances are at most \(d^2/4\) because each channel mean lies in \([g_1,g_m]\).
\end{proof}

\section{Nominal Thresholds and Weights}
\label{sec:nominal_thresholds_and_weights}

\subsection{Equal Nominal Thresholds}
\label{subsec:equal_nominal_thresholds}

At equal nominal thresholds, all choices of fixed positive weights give the same conditional mean of \(\bar\tau\) given \(Y\) and a nonempty recorded index set.

For inputs with recorded index sets \(I_1,I_2\), consider rules in Definition~\ref{def:waveform_onset_difference_estimator} of the form
\[
  T_{1,2}(\mathbf x,\mathbf y)
    =\sum_{n\in I_1}a_n^{(1)}x_n+\sum_{n\in I_2}a_n^{(2)}y_n,
\]
where the real coefficients depend only on \(I_1,I_2\).

\begin{theorem}[Optimal linear rules at equal nominal thresholds]
\label{thm:optimal_equal_weights}
At equal nominal thresholds within each channel, the difference of the two arithmetic means minimizes the conditional variance given \(R\) among these linear rules. For any fixed threshold \(n\) in channel \(i\), the arithmetic mean satisfies
\begin{IEEEeqnarray}{l}
  \operatorname{Var}(\bar\tau\,\vert\,R_i)
    =\operatorname{Var}(\mu_n(Y)\,\vert\,R_i)
     +\Exp\!\left[\frac{S_n^2(Y)}{\lvert\mathcal I_{\mathrm{rec}}\rvert}
                   \,\middle|\,R_i\right].\IEEEeqnarraynumspace
  \label{eq:minimum_channel_variance}
\end{IEEEeqnarray}
\end{theorem}

\begin{proof}
Shifts preserve each recorded index set, so the coefficients stay fixed. Applying the shift property to each input gives \(\sum_{n\in I_1}a_n^{(1)}=1\) and \(\sum_{n\in I_2}a_n^{(2)}=-1\). Given both signals and both sets on \(R\), the finite times are independent as in Proposition~\ref{prop:conditional_variance}. Within each channel, equal nominal thresholds and identical noise and jitter laws give these times the same conditional distribution. The coefficient sums therefore give every rule the same conditional mean. Each channel contributes \(S_n^2(Y)\sum_{k\in\mathcal I_{\mathrm{rec}}}a_k^2\) to the conditional variance, where \(n\) is fixed in that channel and \(a_k\) are its coefficients. Cauchy--Schwarz gives
\[
  \sum_{k\in\mathcal I_{\mathrm{rec}}}a_k^2
  \ge \frac{1}{\lvert\mathcal I_{\mathrm{rec}}\rvert}
      \left(\sum_{k\in\mathcal I_{\mathrm{rec}}}a_k\right)^2
  =\frac{1}{\lvert\mathcal I_{\mathrm{rec}}\rvert}.
\]
The difference of the arithmetic means attains equality in both channels for every pair of nonempty recorded index sets. The law of total variance then gives optimality conditional on \(R\). Substituting the equal weights and common conditional moments in \eqref{eq:channel_conditional_variance} gives \eqref{eq:minimum_channel_variance}.
\end{proof}

At equal nominal thresholds, we omit \(n\) from the shared-jitter CDF, recording probability, and moments given \(Y\). Under this conditional law, \(\lvert\mathcal I_{\mathrm{rec}}\rvert\) is binomial with parameters \(N_i\) and \(p_{\mathrm{sh}}(Y)\), so
\[
 \Prob_{\mathrm{sh}}(R_i\mid Y)=1-(1-p_{\mathrm{sh}}(Y))^{N_i}.
\]

\begin{corollary}[Conditional bias at equal nominal thresholds]
\label{cor:equal_threshold_bias}
In Theorem~\ref{thm:grid_bias}, suppose each channel uses a common nominal threshold. Under either jitter model, all fixed positive weights give the same conditional bias~\eqref{eq:conditional_bias}.

\refstepcounter{corpart}\label{part:equal_bias_grid}%
(\thecorpart) Shared-jitter formula. Equation~\eqref{eq:shared_channel_mean} reduces to
\begin{multline*}
 \bar\mu_{\mathrm{sh}}=g_m-\frac{\Delta_i}{\Prob_{\mathrm{sh}}(R_i)}
   \Exp\!\Biggl[\left(\sum_{j<m} F_{\mathrm{sh}}(g_j\mid Y)\right)\\
 {}\times\sum_{\ell=0}^{N_i-1}(1-p_{\mathrm{sh}}(Y))^\ell\Biggr].
\end{multline*}

\refstepcounter{corpart}\label{part:equal_bias_error}%
\textup{(\thecorpart) Error bound for the shared-jitter approximation.} Equation~\eqref{eq:grid_bias_error} holds with \(B(t)=1-(1-B_n(t))^{N_i}\) for any threshold \(n\) in the channel.
\end{corollary}

\begin{proof}
Given \(Y\) and a nonempty recorded index set, the recorded times have a common conditional mean, which their normalized weighted mean preserves. The weights do not affect which thresholds record, so averaging given \(R_i\) proves the bias claim under either model. Under shared jitter this gives
\[
 \Prob_{\mathrm{sh}}(R_i)\,\bar\mu_{\mathrm{sh}}
 =\Exp[\Prob_{\mathrm{sh}}(R_i\mid Y)\,\mu_{\mathrm{sh}}(Y)].
\]
For \(p=p_{\mathrm{sh}}(Y)>0\), substitute the grid formula for \(\mu_{\mathrm{sh}}(Y)\) and expand \([1-(1-p)^{N_i}]/p\) as a geometric sum. At \(p=0\), \(\Prob_{\mathrm{sh}}(R_i\mid Y)\) and \(F_{\mathrm{sh}}(g_j\mid Y)\) vanish for all \(j\). Part~(\ref{part:equal_bias_error}) follows by taking one group of size \(N_i\).
\end{proof}

\begin{corollary}[Conditional variance of the arithmetic mean at equal nominal thresholds]
\label{cor:grid_channel_variance}\label{prop:grid_channel_variance}
Suppose channel \(i\) satisfies the assumptions of Theorem~\ref{thm:arbitrary_grid_variance} with equal nominal thresholds and equal weights.

\refstepcounter{corpart}\label{part:equal_variance_grid}%
\textup{(\thecorpart) Shared-jitter formula.} The arithmetic mean has conditional variance
\begin{multline}
 \operatorname{Var}_{\mathrm{sh}}(\bar\tau\mid R_i)
 =\frac{1}{\Prob_{\mathrm{sh}}(R_i)}
   \Exp\!\Biggl[\sum_{k=1}^{N_i}
   \Prob_{\mathrm{sh}}(\lvert\mathcal I_{\mathrm{rec}}\rvert=k\mid Y)\\
 {}\times\left((\mu_{\mathrm{sh}}(Y)-\bar\mu_{\mathrm{sh}})^2
               +\frac{S_{\mathrm{sh}}^2(Y)}{k}\right)\Biggr].
 \label{eq:grid_channel_variance}
\end{multline}

\refstepcounter{corpart}\label{part:equal_variance_error}%
\textup{(\thecorpart) Error bounds.} Apply~\eqref{eq:arbitrary_grid_error} with \(\widetilde w_n=1/|I|\) and \(B(t)=1-(1-B_n(t))^{N_i}\) for any threshold \(n\). If every analog crossing with mark \(\pm1\) remains in \(W_i\) after jitter and quantization almost surely under both models, then \(\rho=0\) and \(\delta_{n,j}\ge0\).
\end{corollary}

\begin{proof}
For (\ref{part:equal_variance_grid}), given \(Y\) and a nonempty recorded index set \(I\) of size \(k\), the finite times have common mean \(\mu_{\mathrm{sh}}(Y)\) and variance \(S_{\mathrm{sh}}^2(Y)\) under shared jitter. Grouping the terms of~\eqref{eq:arbitrary_grid_variance} by \(k\) gives~\eqref{eq:grid_channel_variance}.

For (\ref{part:equal_variance_error}), \(\mu_{I,\mathrm{sh}}(C)\) is the arithmetic mean of the \(\mu_{n,\mathrm{sh}}(C)\) over \(n\in I\). Thus
\[
 \begin{aligned}
 L_{n,j}&=\frac{\Delta_i}{k^2}\bigl(g_j+g_{j+1}-2\mu_{n,\mathrm{sh}}(C)\bigr)\\
       &\quad{}+\frac{2\Delta_i}{k}\bigl(\mu_{I,\mathrm{sh}}(C)-\bar\mu_{\mathrm{sh}}\bigr).
 \end{aligned}
\]
The ordered-pair sum is \(\bigl[(\sum_{n\in I}e_n)^2-\sum_{n\in I}e_n^2\bigr]/k^2\). All thresholds form one group in \(B(t)\).

Under the window assumption, \(\mathcal I_{\mathrm{rec}}=\{n:C_n(\R)>0\}\) in both models, so their laws of \((C,\mathcal I_{\mathrm{rec}})\) given \(R_i\) agree. For \(n\in I\), list the atoms \(s_\ell\) of \(C_n\) in time order. Write \(u_\ell=w_{g_j}(s_\ell)\) for the probability of inclusion by \(g_j\) after jitter and quantization~\cite[Sec.~IV-B1]{qiu2026sampling}. A shared shift preserves their order after quantization, giving the CDF \(u_1\). Independent shifts give \(1-\prod_\ell(1-u_\ell)\). The difference \(\delta_{n,j}=(1-u_1)[1-\prod_{\ell>1}(1-u_\ell)]\) is nonnegative. The union bound gives
\[
 b_{n,j}=(1-u_1)\min\!\left\{1,\sum_{\ell>1}u_\ell\right\},
\]
which vanishes for a single crossing.
\end{proof}

For \(N_i>1\), a common nominal threshold that minimizes the variance in~\eqref{eq:minimum_channel_variance} need not minimize the conditional SD of the first recorded crossing time at a single threshold, as defined in~\cite[Sec.~IV-C, (35)]{qiu2026sampling}.

\subsection{Unequal Nominal Thresholds}
\label{subsec:unequal_nominal_thresholds}

At unequal nominal thresholds, the conditional means \(\mu_n(Y)\) can be less correlated across thresholds. The variance of the arithmetic mean given \(R_i\) can then decrease even if some single-threshold variances conditional on recording increase.

Fix \(N_i\ge2\) and a set of admissible nominal threshold settings, each with \(\Prob(R_i)>0\), including at least one setting with equal thresholds. The equal-threshold benchmark is the infimum of~\eqref{eq:minimum_channel_variance} over admissible common nominal thresholds with equal weights.

Normalize the fixed positive weights so that \(\sum_n w_n=1\). For \(x\in[g_1,g_m]\), let \(\widetilde{\tau}_n(x)\) equal \(\tau_n\) if threshold \(n\) records and \(x\) otherwise, and let \(p_n=\Prob(\tau_n<\infty)\) be the recording probability at threshold \(n\). One may always take \(b_{\mathrm{var}}=0\) below. To use \(b_{\mathrm{var}}>0\), assume that at every admissible setting, given the analog crossings \(C\) and the nonempty recorded index set \(\mathcal I_{\mathrm{rec}}\), the recorded times are conditionally uncorrelated and each has conditional variance at least \(b_{\mathrm{var}}\), almost surely.

\begin{proposition}[Lower bound for the variance of the weighted channel mean]
\label{prop:pairwise_variance_bound}
Suppose that, for some \(L\ge b_{\mathrm{var}}/(N_i-1)\), every admissible setting, every choice of normalized positive weights and every \(x\in[g_1,g_m]\) satisfy
\begin{equation}
 \begin{aligned}[b]
 &\Exp\!\left[\left(\sum_n w_n\widetilde{\tau}_n(x)-x\right)^2\right]\\
 &\quad{}+\frac{b_{\mathrm{var}}}{N_i-1}\sum_{n,k}w_nw_k\bigl[1-\min(p_n,p_k)\bigr]\ge L .
 \end{aligned}
 \label{eq:pairwise_variance_bound}
\end{equation}
Then \(\operatorname{Var}(\bar\tau\mid R_i)\ge L\) throughout this class. Allowing the thresholds and weights to vary reduces the variance infimum by at most the benchmark minus \(L\).
\end{proposition}

\begin{proof}
Take \(x=\Exp[\bar\tau\mid R_i]\in[g_1,g_m]\) and put \(U=\sum_n w_n\widetilde{\tau}_n(x)-x\), \(w(I)=\sum_{n\in I}w_n\), and \(c=b_{\mathrm{var}}/(N_i-1)\). By~\eqref{eq:mean_crossing_time_difference}, \(U=w(\mathcal I_{\mathrm{rec}})(\bar\tau-x)\) on \(R_i\), and \(U=w(\mathcal I_{\mathrm{rec}})=0\) off \(R_i\).

Given \(C\) and \(\mathcal I_{\mathrm{rec}}=I\) with \(1\le |I|<N_i\), the conditional variance bound and Cauchy--Schwarz give
\[
 \Exp[(\bar\tau-x)^2\mid C,\mathcal I_{\mathrm{rec}}=I]\ge
 b_{\mathrm{var}}\sum_{n\in I}\widetilde w_n^2\ge b_{\mathrm{var}}/|I|\ge c.
\]
For \(b_{\mathrm{var}}=0\) this follows from nonnegativity. On \(R_i\), \((\bar\tau-x)^2-U^2=(1-w(\mathcal I_{\mathrm{rec}})^2)(\bar\tau-x)^2\), which vanishes on a complete record. Averaging gives
\[
 \Prob(R_i)\operatorname{Var}(\bar\tau\mid R_i)
 \ \ge\ \Exp[U^2]+c\bigl(\Prob(R_i)-\Exp[w(\mathcal I_{\mathrm{rec}})^2]\bigr).
\]
Expanding \(1-\Exp[w(\mathcal I_{\mathrm{rec}})^2]\) gives the sum, with weights \(w_nw_k\), of the probabilities that at least one of \(n,k\) is missed. Each probability is at least \(1-\min(p_n,p_k)\), including when \(n=k\). Thus~\eqref{eq:pairwise_variance_bound} bounds the right-hand side below by \(L-c\Prob(R_i^c)\ge L\Prob(R_i)\). Division by \(\Prob(R_i)>0\) and taking the infimum over settings and weights give the two claims.
\end{proof}

\section{CRB Conditional on Recording}
\label{sec:cramer_rao_bound}

We seek the CRB for \(\Delta t_{\mathrm{sig}}\) from one pair \((\bm\tau^{(1)},\bm\tau^{(2)})\) given \(R\). The two waveform onsets vary in an open neighborhood of the parameter pair of interest, with all other parameters fixed and known. Each onset affects only its own channel law. In channel \(i\), a dot denotes differentiation with respect to \(t_{\mathrm{sig}}^{(i)}\) at fixed windows and grid points.

In one channel let \(q_{\mathbf x}=\Prob(\bm\tau=\mathbf x)\), with \(\bm\infty\) denoting the all-missed record. Let \(I=\{n:x_n<+\infty\}\) be the recorded index set of \(\mathbf x\). For \(\mathcal A\subseteq\{1,\ldots,N_i\}\), replace \(g_j\) by \(g_j-\Delta_i\) and \(+\infty\) by \(g_m\) at indices of \(\mathbf x\) in \(\mathcal A\). The finite cutoffs form the vector \(\bm t_{\mathcal A}\), indexed by \(I\cup\mathcal A\). Under the path and boundary conditions of~\cite[Th.~1(i), (30)]{qiu2026sampling}, the shared-jitter joint CDF gives
\begin{equation}
 q_{\mathbf x,\mathrm{sh}}=\sum_{\mathcal A}(-1)^{|\mathcal A|}
     F_{I\cup\mathcal A,\mathrm{sh}}(\bm t_{\mathcal A}).
 \label{eq:shared_record_mass}
\end{equation}
The CDF is one for the empty index set and zero if any cutoff is below \(g_1\). The same sum with \(\dot F_{I\cup\mathcal A,\mathrm{sh}}\) gives \(\dot q_{\mathbf x,\mathrm{sh}}\).

For each jitter model considered, assume near the onsets of interest that each \(q_{\mathbf x}\) is differentiable, \(\Prob(R_i)>0\), the conditional law of \(\bm\tau\) given \(R_i\) has locally constant support, and channel information is positive and finite. Local unbiasedness means that the conditional bias and its derivatives with respect to both onsets vanish at the parameter pair of interest.

\begin{proposition}[Fisher information and the CRB conditional on recording]
\label{prop:conditional_fisher_information}
Let \(r=\Prob(R_i)=1-q_{\bm\infty}\) be the channel recording probability. The information about \(t_{\mathrm{sig}}^{(i)}\) given \(R_i\) is
\begin{equation}
 \mathcal J_i=\frac1r
 \sum_{\substack{\mathbf x\ne\bm\infty\\q_{\mathbf x}>0}}
       \frac{\dot q_{\mathbf x}^{\,2}}{q_{\mathbf x}}
       -\left(\frac{\dot r}{r}\right)^2 .
 \label{eq:channel_fisher_information}
\end{equation}
For locally unbiased estimation of \(\Delta t_{\mathrm{sig}}\) given \(R\), the variance CRB is
\begin{equation}
 \mathrm{CRB}=\frac{1}{\mathcal J_1}+\frac{1}{\mathcal J_2}.
 \label{eq:onset_difference_crb}
\end{equation}
\end{proposition}

\begin{proof}
Given \(R_i\), record \(\mathbf x\ne\bm\infty\) has probability \(q_{\mathbf x}/r\). Expanding the conditional second moment of its score \(\dot q_{\mathbf x}/q_{\mathbf x}-\dot r/r\) and using \(\sum_{\mathbf x\ne\bm\infty}\dot q_{\mathbf x}=\dot r\) gives~\eqref{eq:channel_fisher_information}~\cite{routtenberg2016estimation}. Given \(R\), the channel records remain independent, so the information matrix for \((t_{\mathrm{sig}}^{(1)},t_{\mathrm{sig}}^{(2)})\) is \(\operatorname{diag}(\mathcal J_1,\mathcal J_2)\). Applying the multiparameter CRB~\cite[Ch.~2, Th.~6.6]{lehmann1998theory} with gradient \((1,-1)^{\mathsf T}\) gives~\eqref{eq:onset_difference_crb}.
\end{proof}

\section{Numerical Experiments}
\label{sec:numerical_experiments}

\subsection{Experimental Setup}
\label{subsec:experimental_setup}

\subsubsection{Model and Parameters}
\label{subsubsec:model_and_parameters}

\begin{figure}[!b]
  \centering
  \includegraphics[width=\columnwidth]{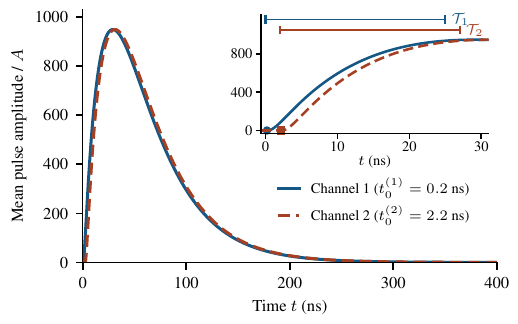}
  \caption{Mean pulses in the two channels, normalized by the amplitude scale \(A\) of the mean single-photon response. In the inset, the circle and square mark the photon-arrival onsets \(t_0^{(1)}\) and \(t_0^{(2)}\). Horizontal bars mark the observation windows \(\mathcal T_1\) and \(\mathcal T_2\).}
  \label{fig:two_channel_mean_pulses}
\end{figure}

The shared-jitter calculations and waveform Monte Carlo (MC) simulations use two independent detector channels with \(N=N_1=N_2\) thresholds each. Channel~1 uses the biexponential--Gaussian model of~\cite[Sec.~IV-D]{qiu2026sampling} with the signal and sampler parameters of~\cite[Sec.~V-A]{qiu2026sampling}. Its photon-arrival onset is \(t_0^{(1)}=0.2\,\mathrm{ns}\), its observation window is \(\mathcal T_1=[0,25]\,\mathrm{ns}\), and its recording window is \(W_1=(-0.3,25.3)\,\mathrm{ns}\). Channel~2 uses the same settings with the onset and both windows shifted by \(2\,\mathrm{ns}\), giving \(t_0^{(2)}=2.2\,\mathrm{ns}\), \(\mathcal T_2=[2,27]\,\mathrm{ns}\), and \(W_2=(1.7,27.3)\,\mathrm{ns}\). For these windows, \(t_{\mathrm{sig}}^{(i)}=t_0^{(i)}\) in each channel~\cite[Supplemental Cor.~5]{qiu2026sampling}, so \(\Delta t_{\mathrm{sig}}=-2\,\mathrm{ns}\) [Fig.~\ref{fig:two_channel_mean_pulses}].

\begin{figure*}[!t]
  \centering
  \begin{overpic}[width=\textwidth]{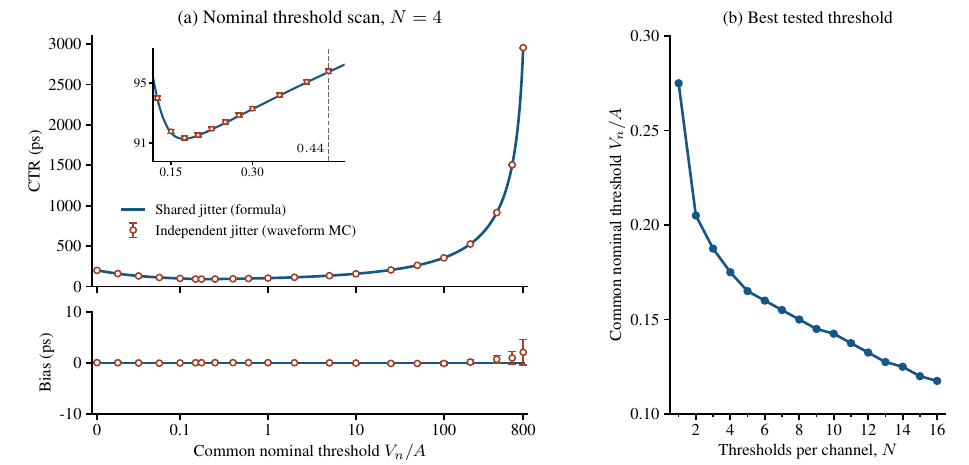}
    \renewcommand*{\theHfigurepanel}{equal-threshold-scan.\arabic{figurepanel}}%
    \setcounter{figurepanel}{0}%
    \put(22,47.5){\refstepcounter{figurepanel}\label{panel:equal_voltage_scan}}%
    \put(75,47.5){\refstepcounter{figurepanel}\label{panel:equal_optimal_voltage}}%
  \end{overpic}
  \caption{(\ref{panel:equal_voltage_scan}) CTR and conditional bias versus normalized common level \(V_n/A\) for \(N=4\) thresholds per channel. The main horizontal axis is linear from \(0\) to \(0.1\) and logarithmic above \(0.1\). The lines give the shared-jitter CTR estimate and conditional bias. Open circles show independent-jitter waveform MC estimates at selected thresholds. Error bars give approximate pointwise 95\% confidence intervals. The inset shows the region near the CTR minimum on a linear scale. (\ref{panel:equal_optimal_voltage}) Tested threshold with the smallest estimated shared-jitter CTR for each \(N\).}
  \label{fig:equal_threshold_scan}
\end{figure*}

\subsubsection{Numerical Methods}
\label{subsubsec:experimental_methods}

Within each channel, the thresholds share one signal path and have independent threshold noise paths. We locate analog crossings with mark \(\pm1\) by linear interpolation on a \(10\,\mathrm{ps}\) mesh augmented by photon arrivals~\cite[Sec.~V-B]{qiu2026sampling}. For shared-jitter moments, we integrate over one Gaussian shift per threshold given these crossings, neglecting window escapes after quantization that require shifts of at least \(14.5\) jitter SDs. We normalize the weights over the thresholds that record, as in~\eqref{eq:mean_crossing_time_difference}, and average over paths conditional on \(R_i\). The channel moments then give bias and CTR by~\eqref{eq:conditional_bias}, \eqref{eq:conditional_variance}, and~\eqref{eq:ctr_definition}.

Waveform MC draws independent jitter for each crossing, rounds to the \(20\,\mathrm{ps}\) quantization grid, and retains the earliest time in \(W_i\) at each threshold. Among pairs satisfying \(R\), the mean and SD of \(\widehat{\Delta t}-\Delta t_{\mathrm{sig}}\) give the estimated bias and, via~\eqref{eq:ctr_definition}, CTR. We use block jackknife standard errors~\cite{miller1974jackknife}, preserving the pairing across settings, and pointwise \(95\%\) Student-\(t\) intervals for the MC error bars.

At a fixed common level, let \(E_{16}\) denote the event that a time is recorded at all 16 thresholds in a channel. For pulse pairs satisfying this condition in both channels, average \(\tau_1^{(i)},\ldots,\tau_N^{(i)}\) in each channel \(i\). The waveform contribution in~\eqref{eq:minimum_channel_variance} is then independent of \(N\), and the sampler contribution scales as \(1/N\). Combining the channel variances by~\eqref{eq:conditional_variance} and~\eqref{eq:ctr_definition} gives
\begin{equation}
  \mathrm{CTR}(N)=\sqrt{\gamma+\frac{\zeta}{N}}.
  \label{eq:ctr_count_fit}
\end{equation}
Here \(\gamma\) and \(\zeta/N\) are the waveform and sampler contributions to squared CTR for complete records. We fit the same functional form by unweighted least squares to the independent-jitter MC estimates. At each \(N\), the MC estimate is conditional on \(R\): at least one of \(\tau_1^{(i)},\ldots,\tau_N^{(i)}\) must be finite in each channel \(i\).

At equal nominal thresholds, sorting the times (including \(+\infty\)) preserves Fisher information because permutations are equiprobable at every onset~\cite[Ch.~1, Th.~6.5]{lehmann1998theory}. For each sorted record, we estimate the onset derivative of its probability by Poisson importance sampling~\cite{glynn1990likelihood,leskela2024information} (\(1{,}048{,}576\) pulses) and the reciprocal probability~\cite{wei2024estimating} using an independent sample from the nominal model (\(524{,}288\) pulses). The channels have equal information in~\eqref{eq:onset_difference_crb}, giving a lower bound of \(2\sqrt{2\ln 2}\sqrt{\mathrm{CRB}}\) on CTR for locally unbiased estimation. See Supplemental Sec.~\ref*{si-sec:supp_crb_computation} for computational details.

At unequal thresholds, we fit positive weights by minimizing the estimated shared-jitter variance on common pulses. For the empirical variance bound, we compute the pairwise moments of \(\widetilde{\tau}_n(x)\) and \(\widetilde{\tau}_k(x)\) for all pairs of nominal thresholds on the grid, including repeated values. To check~\eqref{eq:pairwise_variance_bound} for every setting with four thresholds per channel, we subdivide the ranges of grid indices for the nominal thresholds, replacement values \(x\in[g_1,g_m]\), and normalized weights. On each region we bound the covariances with downward-rounded Bernstein coefficients~\cite[Sec.~3]{garloff1986convergent} and retain the squared mean and the correction for missed thresholds.

\subsection{Equal Nominal Thresholds}
\label{subsec:experiments_equal_nominal_thresholds}

\subsubsection{Nominal Threshold Scan}
\label{subsubsec:equal_threshold_settings}

In both channels, all \(N\) thresholds are set to the same nominal amplitude level \(V_n\), with \(N\in\{1,\ldots,16\}\). Channel \(i\) averages the finite entries of \(\bm\tau^{(i)}\). For each \(N\) we scan \(V_n/A\) from 0 to 800, with steps of \(0.0025\), \(0.025\), \(0.1\), and \(1\) on the intervals separated by \(0.5\), \(2\), and \(10\), respectively.

At each setting, we use the same \(1{,}048{,}576\) independent channel pairs for the shared-jitter estimates from Corollaries~\ref{cor:equal_threshold_bias}(\ref{part:equal_bias_grid}) and~\ref{cor:grid_channel_variance}(\ref{part:equal_variance_grid}) and for independent-jitter waveform MC.

At \(N=4\), the smallest estimated shared-jitter CTR among the tested levels is \(91.29\,\mathrm{ps}\) at \(0.175A\), where independent-jitter MC gives \(91.35\,\mathrm{ps}\) [Fig.~\ref{fig:equal_threshold_scan}(\ref{panel:equal_voltage_scan})]. Across this scan, the estimates differ by at most \(0.15\%\) of the shared-jitter estimate. The \(2\,\mathrm{ns}\) channel shift is exactly 100 quantization steps, so the mean recording delays in~\eqref{eq:conditional_bias} are equal and both jitter models have zero conditional bias throughout the scan. The estimated bound on the conditional bias error from Corollary~\ref{cor:equal_threshold_bias}(\ref{part:equal_bias_error}) was largest at \(V_n/A=0\), reaching \(0.023\%\) of \(\lvert\Delta t_{\mathrm{sig}}\rvert\). In a separate check at eight nominal threshold levels, all independent-jitter CTR estimates fell within the empirical bounds computed using Corollary~\ref{cor:grid_channel_variance}(\ref{part:equal_variance_error}), with the widest interval relative to the shared-jitter CTR at \(V_n/A=0\) (\(-0.041\%\) to \(+0.041\%\)).

The best tested level decreases from \(0.275A\) at \(N=1\) to \(0.1175A\) at \(N=16\) [Fig.~\ref{fig:equal_threshold_scan}(\ref{panel:equal_optimal_voltage})]. For every \(N\), it lies below the minimum threshold adopted to limit false triggers, \(0.44A\) above baseline. This value corresponds to three times the baseline noise SD measured by Seifert et al.~\cite[Table~II]{seifert2012comprehensive}, converted to model units using their mean single-cell amplitude as in~\cite[Sec.~V-D]{qiu2026sampling}. From \(0.44A\) to \(800A\), the estimated shared-jitter CTR increases at each successive tested level for every \(N\). We therefore use \(0.44A\) for the fixed-threshold comparison.

\subsubsection{CTR versus the Number of Thresholds}
\label{subsubsec:equal_threshold_ctr}

\begin{figure}[!t]
  \centering
  \includegraphics[width=\columnwidth]{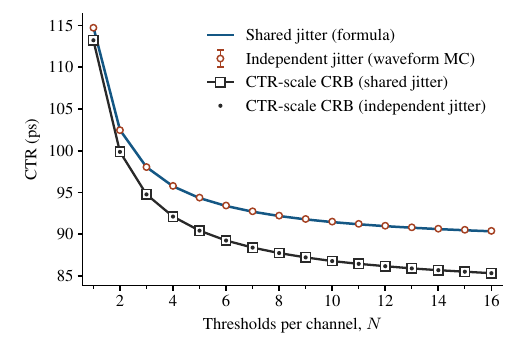}
  \caption{CTR versus the number of thresholds per channel, \(N\), with all thresholds set to \(0.44A\) and weighted equally. The blue line gives the shared-jitter formula estimates. Open circles show independent-jitter waveform MC estimates with approximate pointwise 95\% confidence intervals. Open squares and filled dots give the CTR-scale CRB estimates from Proposition~\ref{prop:conditional_fisher_information} under shared and independent jitter, respectively. The two CRB estimates coincide for every \(N\).}
  \label{fig:equal_threshold_count}
\end{figure}

At \(0.44A\), increasing \(N\) from 1 to 16 reduces the independent-jitter MC estimate of CTR from \(114.75\) to \(90.39\,\mathrm{ps}\) [Fig.~\ref{fig:equal_threshold_count}]. The fit of~\eqref{eq:ctr_count_fit} to these MC estimates gives \((\gamma,\zeta)=(7839,5326)\,\mathrm{ps}^2\), with a maximum absolute residual of \(0.0201\,\mathrm{ps}\). Under shared jitter, the coefficients for complete records are \(\gamma=16\ln 2\,\operatorname{Var}_{\mathrm{sh}}(\mu_{\mathrm{sh}}(Y)\mid E_{16})\) and \(\zeta=16\ln 2\,\Exp_{\mathrm{sh}}[S_{\mathrm{sh}}^2(Y)\mid E_{16}]\). All 16 thresholds recorded a time on each pulse used to estimate these coefficients, giving \((7814,5363)\,\mathrm{ps}^2\).

The estimated CTR-scale CRB decreases from \(113.2\) to \(85.3\,\mathrm{ps}\) as \(N\) increases from 1 to 16. Both models give identical estimates because each threshold had exactly one crossing with mark \(\pm1\) on every pulse in both CRB samples, and the models used the same jitter draw for that crossing. The block jackknife standard errors were below \(0.15\,\mathrm{ps}\), and halving the nominal reference sample changed each estimate by less than \(0.004\,\mathrm{ps}\).

At each setting in Fig.~\ref{fig:equal_threshold_count}, the difference of the two arithmetic means attains the minimum conditional variance within the linear class of Theorem~\ref{thm:optimal_equal_weights}. An efficiency interpretation of the gap to the estimated CRB requires local unbiasedness at the simulated onsets (Proposition~\ref{prop:conditional_fisher_information}).

\subsection{Unequal Nominal Thresholds}
\label{subsec:experiments_unequal_nominal_thresholds}

For both equal and unequal thresholds, we used the full \(1{,}131\)-point grid, including levels below \(0.44A\). We evaluated the shared-jitter CTR on \(16{,}384\) pulses, averaging over permutations of the threshold indices. With four equally weighted thresholds per channel set to a common level, the lowest CTR was \(90.729\,\mathrm{ps}\) at \(0.1825A\). A design with three thresholds set to \(0.1475A\) and the fourth to \(1.3A\), weighted in the ratio \(251:251:251:247\), gave a CTR of \(90.464\,\mathrm{ps}\). Across the empirical configurations, the smallest variance of a recorded time conditional on the analog crossings and the recorded index set was \(433.33\,\mathrm{ps}^2\). Taking \(b_{\mathrm{var}}=432\,\mathrm{ps}^2\) in Proposition~\ref{prop:pairwise_variance_bound} gave a conditional channel variance of at least \(737.10\,\mathrm{ps}^2\), hence a CTR of at least \(90.414\,\mathrm{ps}\), for every setting of four thresholds per channel on the grid and all fixed positive weights. For this empirical distribution, the CTR infimum over nominal thresholds and weights was therefore \(0.2917\%\) to \(0.3470\%\) below the equal-threshold CTR of \(90.729\,\mathrm{ps}\).

\section{Conclusion}
\label{sec:conclusion}

For arbitrary nominal thresholds and fixed positive weights, the distributions of first recorded crossing times give grid formulas for the bias and variance of the difference between weighted channel means, conditional on both channels recording. These formulas are exact when timing jitter is shared within each threshold, and the error bounds apply when jitter is independent across crossings. When the nominal thresholds coincide within each channel, the difference of arithmetic means attains the minimum conditional variance among shift-equivariant linear estimators. For the same pulses recorded at every threshold, averaging the times from \(N\) thresholds at the common level leaves the waveform contribution to channel variance unchanged and divides the sampler contribution by \(N\). For a fixed number of thresholds per channel, pairwise moments and recording probabilities bound how far varying the thresholds and fixed positive weights can reduce channel variance below the best common-threshold value. For locally unbiased estimation of the onset difference, the conditional CRB is \(1/\mathcal J_1+1/\mathcal J_2\), where \(\mathcal J_i\) is the Fisher information about the onset in channel \(i\) conditional on that channel recording.

In the biexponential--Gaussian scintillation example, increasing the number \(N\) of thresholds per channel from 1 to 16 at a common level of \(0.44A\) reduced the simulated CTR from \(114.75\) to \(90.39\,\mathrm{ps}\), a reduction of \(21.2\%\). At \(N=4\), the simulated CTR was already \(95.79\,\mathrm{ps}\), leaving a further reduction of only \(5.4\,\mathrm{ps}\) when \(N\) was increased to 16. Over the same range of \(N\), the estimated CRB on the CTR scale decreased from \(113.2\) to \(85.3\,\mathrm{ps}\). In a separate comparison with four thresholds per channel, the best common threshold on the full grid gave a CTR of \(90.729\,\mathrm{ps}\) with equal weights. Setting three thresholds to \(0.1475A\) and the fourth to \(1.3A\) and fitting their weights reduced the CTR to \(90.464\,\mathrm{ps}\). For this empirical distribution, these values and the lower bound of \(90.414\,\mathrm{ps}\) place the largest further reduction achievable by adjusting the levels and fixed positive weights on that grid between \(0.29\%\) and \(0.35\%\) relative to the best common threshold.

\section*{Acknowledgment}

The authors used OpenAI GPT to help develop the probabilistic framework and derive the results in Sections~\ref{sec:estimator_construction}--\ref{sec:cramer_rao_bound} and the Supplemental Material. They also used it to design simulations, write code, prepare figures, and interpret results in Section~\ref{sec:numerical_experiments}, and to draft and edit the text throughout.

\bibliographystyle{IEEEtran}
\bibliography{references}

\makeatletter
\edef\@currentlabel{\arabic{equation}}\label{main-equation-count}
\edef\@currentlabel{\arabic{proposition}}\label{main-proposition-count}
\edef\@currentlabel{\arabic{corollary}}\label{main-corollary-count}
\makeatother

\end{document}


\setlength{\abovedisplayskip}{5.25pt}
\setlength{\belowdisplayskip}{\abovedisplayskip}
\setlength{\abovedisplayshortskip}{\abovedisplayskip}
\setlength{\belowdisplayshortskip}{\abovedisplayskip}
\raggedbottom
\clubpenalty=10000
\widowpenalty=10000
\displaywidowpenalty=10000
\interdisplaylinepenalty=10000
\setlength{\emergencystretch}{5em}

\title{Supplemental Material for\\ Multi-Threshold Sampling: Estimating Waveform Onset Differences from First Recorded Crossing Times}
\author{Ao Qiu and Qingguo Xie}
\maketitle

\setcounter{proposition}{\getrefnumber{main-proposition-count}}
\setcounter{corollary}{\getrefnumber{main-corollary-count}}
\setcounter{equation}{\getrefnumber{main-equation-count}}

\section{Minimum Conditional Variance}
\label{sec:supp_minimum_conditional_variance}

On \(R_i\), set \(\bm\tau_{\mathrm c}^{(i)}=\bm\tau^{(i)}-\bar\tau^{(i)}\) using the weighted mean in~\mainequationref{eq:mean_crossing_time_difference}. On \(R\), write \(\bm\tau_{\mathrm c}=(\bm\tau_{\mathrm c}^{(1)},\bm\tau_{\mathrm c}^{(2)})\). Centering preserves \(+\infty\), the recorded index sets, and all within-channel differences between finite times.

\begin{proposition}[Estimator attaining the minimum conditional variance]
\label{prop:supp_minimum_variance_estimator}
Under the assumptions of Sec.~\ref*{sec:estimator_construction} of the main article, fix the joint distribution of \((\bm\tau^{(1)},\bm\tau^{(2)})\). The rule
\begin{equation}
  \widehat{\Delta t}_*
    = \widehat{\Delta t}
      -\bigl(\Exp[\widehat{\Delta t}\mid\bm\tau_{\mathrm c},R]
           -\Exp[\widehat{\Delta t}\mid R]\bigr)
  \label{eq:supp_minimum_variance_estimator}
\end{equation}
preserves the conditional mean of \(\widehat{\Delta t}\). Its variance given \(R\) is minimal among the rules in Definition~\ref*{def:waveform_onset_difference_estimator} and is given by
\begin{equation}
  \Var(\widehat{\Delta t}_*\mid R)
    =\Exp\bigl[\Var(\widehat{\Delta t}\mid\bm\tau_{\mathrm c},R)\mid R\bigr].
  \label{eq:supp_minimum_variance}
\end{equation}
\end{proposition}

\begin{proof}
The recording windows contain finitely many grid points, so there are only finitely many possible records and every rule has finite variance. For any rule in Definition~\ref*{def:waveform_onset_difference_estimator}, shifting each input vector by the negative of its weighted mean gives, on \(R\),
\[
 T_{1,2}(\bm\tau^{(1)},\bm\tau^{(2)})-\widehat{\Delta t}
 =T_{1,2}(\bm\tau_{\mathrm c}^{(1)},\bm\tau_{\mathrm c}^{(2)}).
\]
Given \(\bm\tau_{\mathrm c},R\), this difference is fixed, so every rule has the same conditional variance as \(\widehat{\Delta t}\)~\cite[cf. Ch.~3, Cor.~1.12(i)]{lehmann1998theory}. By the law of total variance, the right side of \eqref{eq:supp_minimum_variance} is a lower bound for the variance given \(R\). Equality holds exactly when the rule's conditional mean given \(\bm\tau_{\mathrm c},R\) is almost surely constant on \(R\). For \eqref{eq:supp_minimum_variance_estimator} this mean is \(\Exp[\widehat{\Delta t}\mid R]\).

Set the correction in parentheses in \eqref{eq:supp_minimum_variance_estimator} to zero off the finite support of \(\bm\tau_{\mathrm c}\) given \(R\). This gives a Borel function of the centered inputs, invariant under shifts. Under channel exchange, both the weighted-mean difference and the correction change sign, as required by Definition~\ref*{def:waveform_onset_difference_estimator}.
\end{proof}

\begin{corollary}[Optimality criterion for the difference of weighted channel means]
\label{cor:supp_weighted_mean_optimality}
The difference of weighted means in~\mainequationref{eq:mean_crossing_time_difference} attains the minimum in~\eqref{eq:supp_minimum_variance} if and only if each channel satisfies
\begin{equation}
 \Exp[\bar\tau^{(i)}\mid\bm\tau_{\mathrm c}^{(i)},R_i]=\Exp[\bar\tau^{(i)}\mid R_i]
 \label{eq:supp_channel_mean_criterion}
\end{equation}
almost surely given \(R_i\).
\end{corollary}

\begin{proof}
By total variance, the excess over~\eqref{eq:supp_minimum_variance} is \(\Var(\Exp[\widehat{\Delta t}\mid\bm\tau_{\mathrm c},R]\mid R)\). Given \(R\), the channels remain independent and each has its law given \(R_i\). The inner expectation is therefore the difference of the two channel conditional means, and the excess equals
\[
 \sum_{i=1}^2
 \Var\!\left(\Exp[\bar\tau^{(i)}\mid\bm\tau_{\mathrm c}^{(i)},R_i]
        \,\middle|\,R_i\right).
\]
This sum vanishes exactly when both conditional means are almost surely constant. Iterated expectation gives their values in~\eqref{eq:supp_channel_mean_criterion}.
\end{proof}

\section{Computation of the Conditional CRB}
\label{sec:supp_crb_computation}

For Fig.~\ref*{fig:equal_threshold_count}, we evaluate~\mainequationref{eq:channel_fisher_information} in channel~1 under the assumptions of Proposition~\ref*{prop:conditional_fisher_information} for each jitter model. For \(N=1,\ldots,16\), we sort the first recorded crossing times \(\tau_1,\ldots,\tau_N\) at \(0.44A\), retaining ties and every \(+\infty\). For a sorted record \(\mathbf x\), let \(q\) be the sum of \(q_{\mathbf y}\) over all distinct permutations \(\mathbf y\) of \(\mathbf x\). These permutations have equal probabilities at every onset. For \(\mathbf x\ne\bm\infty\) and \(q>0\), their contributions to the sum in~\mainequationref{eq:channel_fisher_information} therefore add to \(\dot q^2/q\).

\subsection{Record Probabilities and Onset Derivatives}

We use the arrival intensity \(\lambda_{\bm\theta}\) of~\cite[Def.~8]{qiu2026sampling} with \(\bm\theta=(\Lambda,t_0,\alpha,\beta)=(4000,0.2,0.1,40)\), measuring time in ns. A dot denotes differentiation with respect to \(t_0=t_{\mathrm{sig}}^{(1)}\) at fixed windows and grid points. We form the proposal intensity \(\lambda_{\mathrm p}\) by setting the onset to \(0.194\) and multiplying the fast exponential in \(\lambda_{\bm\theta}\) by \(0.92\). The proposal is positive throughout the support of the arrival intensity for onsets near \(0.2\). All other random inputs retain their nominal laws.

For photon arrivals \(U_j\) in \([0,25]\) under the proposal, the Poisson likelihood ratio is~\cite{glynn1990likelihood,leskela2024information}
\begin{equation}
 \mathcal L=\exp\!\left\{\int_0^{25}(\lambda_{\mathrm p}-\lambda_{\bm\theta})(t)\,dt\right\}
       \prod_j\frac{\lambda_{\bm\theta}(U_j)}{\lambda_{\mathrm p}(U_j)} .
 \label{eq:supp_crb_weight}
\end{equation}
We differentiate at fixed arrivals. If all \(U_j>t_0\), then \(\dot{\mathcal L}/\mathcal L=\lambda_{\bm\theta}(25)+\sum_j\dot\lambda_{\bm\theta}(U_j)/\lambda_{\bm\theta}(U_j)\). If any \(U_j<t_0\), both \(\mathcal L\) and \(\dot{\mathcal L}\) vanish. An arrival exactly at \(t_0\) has probability zero. Both \(\mathcal L\) and \(\dot{\mathcal L}\) have finite second moments under the proposal.

We generate \(1{,}048{,}576\) proposal pulses and an independent reference sample of \(M=524{,}288\) nominal pulses. We use the mesh and quantization grid of Sec.~\ref*{subsubsec:experimental_methods} and the same first jitter draw at each threshold for both models. We divide each sample into 16 equal blocks. In proposal block \(b\), we sum \(\mathcal L\) and \(\dot{\mathcal L}\) separately over pulses giving \(\mathbf x\) and divide each sum by the total number of pulses in the block. The resulting \(q_b\) and \(\dot q_b\) have expectations \(q\) and \(\dot q\), respectively.

\subsection{Estimation of the Fisher Information}

Squaring \(\dot q_b\) directly adds \(\Var(\dot q_b)\) to \(\dot q^2\) in expectation. We instead multiply residuals from distinct blocks. For any pilot estimate \(s\) of the unconditional score \(\dot q/q\),
\begin{equation}
 \frac{\dot q^2}{q}=2s\dot q-s^2q+\frac{(\dot q-sq)^2}{q}.
 \label{eq:supp_crb_decomposition}
\end{equation}
We fit the pilot on the odd proposal blocks and evaluate~\eqref{eq:supp_crb_decomposition} on the even blocks, then interchange the two sets. Only the residual term requires an estimate of \(1/q\).

For each sorted record \(\mathbf x\ne\bm\infty\), let \(\bar q_{\mathbf x}\) and \(\bar{\dot q}_{\mathbf x}\) be the training block averages of \(q_b\) and \(\dot q_b\). They estimate the total probability \(q\) and its derivative \(\dot q\), respectively. With feature vectors \(\bm f_{\mathbf x}\), we solve
\begin{equation}
 \left(\sum_{\mathbf x\ne\bm\infty}\bar q_{\mathbf x}\bm f_{\mathbf x}\bm f_{\mathbf x}^{\mathsf T}
       +2\times10^{-6}\mathbf I\right)\bm c
   =\sum_{\mathbf x\ne\bm\infty}\bar{\dot q}_{\mathbf x}\bm f_{\mathbf x}
 \label{eq:supp_crb_pilot}
\end{equation}
and clip \(\bm f_{\mathbf x}^{\mathsf T}\bm c\) to \([-250,250]\,\mathrm{ns}^{-1}\) to obtain \(s\).

We express the finite times in units of the \(20\,\mathrm{ps}\) quantization step. We clip their mean to \([9,40]\) and evaluate piecewise linear hat functions at this value. The knots are \(9,12,14,15,\ldots,27,30,34,40\). Each hat equals one at its own knot and zero at the others. For \(N>1\), we append two copies of the hats and an indicator of a partial record. We multiply the first copy by the second central moment minus one, clipped to \([-1,4]\), and the second by the third central moment clipped to \([-4,4]\). We compute both moments about the unclipped mean and divide by the number of finite times. The residual uses the entire sorted record.

Index the \(k\) evaluation blocks by \(b=1,\ldots,k\) and let \(K_{\mathbf x}\) count occurrences of \(\mathbf x\) in the reference sample. We estimate the contribution of \(\mathbf x\) by
\begin{equation}
 \begin{aligned}
 &\widehat{\mathcal S}_{\mathbf x}
   =\frac1k\sum_{b=1}^k(2s\dot q_b-s^2q_b)\\
   &{}+\frac{M+1}{(K_{\mathbf x}+1)k(k-1)}
      \sum_{b\ne b'}(\dot q_b-sq_b)(\dot q_{b'}-sq_{b'}) .
 \end{aligned}
 \label{eq:supp_crb_fold}
\end{equation}
The second sum runs over ordered pairs of distinct blocks. Conditional on the pilot, each product has expectation \((\dot q-sq)^2\). Since \(K_{\mathbf x}\) is binomial with parameters \(M,q\), the independent factor \((M+1)/(K_{\mathbf x}+1)\) has expectation \([1-(1-q)^{M+1}]/q\)~\cite{wei2024estimating}. The conditional expectation of~\eqref{eq:supp_crb_fold} is therefore \(\dot q^2/q-(1-q)^{M+1}(\dot q-sq)^2/q\). The second term quantifies the effect of the finite reference sample before conditioning on recording.

\subsection{Conditioning and Monte Carlo Uncertainty}

We sum~\eqref{eq:supp_crb_fold} over records \(\mathbf x\ne\bm\infty\) observed in either sample. We average the two sums in proportion to their numbers of evaluation blocks to obtain \(\widehat{\mathcal S}\). For the all-missed record, we use all proposal blocks to estimate \(r=1-q_{\bm\infty}\) and \(\dot r=-\dot q_{\bm\infty}\). Equation~\mainequationref{eq:channel_fisher_information} gives \(\widehat{\mathcal J}_1=\widehat{\mathcal S}/\hat r-(\widehat{\dot r}/\hat r)^2\).

Channel~2 is a translation of channel~1 by exactly 100 quantization steps, so the two channels have equal information. For locally unbiased estimation, the estimated variance bound in~\mainequationref{eq:onset_difference_crb} is \(2/\widehat{\mathcal J}_1\). On the CTR scale this gives \(2\sqrt{2\ln 2}\sqrt{2/\widehat{\mathcal J}_1}\) in ns.

For the block jackknife~\cite{miller1974jackknife}, we delete the same block index from both samples and repeat the full calculation, including both pilot fits, for each of the 16 deletions. To assess sensitivity to \(M\), we retain only the first eight reference blocks while keeping all proposal blocks.